\documentclass[conference]{IEEEtran}
\usepackage{tabularx,tabulary}
\usepackage{xurl}
\usepackage{makecell}
\usepackage{cite}
\usepackage{amsmath,amssymb,amsfonts}
\usepackage{graphicx}
\usepackage{textcomp}
\usepackage{xcolor}
\usepackage{algorithm}
\usepackage{algpseudocode}
\def\BibTeX{{\rm B\kern-.05em{\sc i\kern-.025em b}\kern-.08em
    T\kern-.1667em\lower.7ex\hbox{E}\kern-.125emX}}

\usepackage{fancyhdr}
\fancypagestyle{firstpage}{
  \fancyhf{} 
  \fancyfoot[C]{\footnotesize This work has been submitted to the IEEE for possible publication. Copyright may be transferred without notice, after which this version may no longer be accessible.}
}

\begin{document}

\title{Towards Post-Quantum Blockchain Migration: Benchmarking ML-DSA, FN-DSA, and SLH-DSA in Polkadot Substrate\\
}

\author{\IEEEauthorblockN{}
\IEEEauthorblockA{Raman Singh\\
University of the West of Scotland\\
Paisley, United Kingdom\\
raman.singh@uws.ac.uk}
\and
\IEEEauthorblockN{}
\IEEEauthorblockA{Hitesh Tewari\\
Trinity College Dublin\\
Dublin, Ireland \\
htewari@tcd.ie}
}
\maketitle
\thispagestyle{firstpage}
\begin{abstract}
The advancement of post-quantum cryptography and the release of NIST-approved post-quantum digital signature algorithms are supporting the post-quantum migration. Blockchain technology currently relies on classical signature algorithms for transaction signing and validation, which makes blockchain technology vulnerable to post-quantum attacks. In this research, all variants of NIST-approved algorithms such as ML-DSA, FN-DSA and SLH-DSA are integrated into the Polkadot Substrate blockchain and investigated for their suitability. These variants are integrated into Polkadot-SDK as well as the Solochain template. The Subxt library was also modified to include signers based on all variants. A burst of 1000 transactions was submitted to the running modified Solochain using a custom Subxt client. Various performance parameters were recorded for the running Solochain node in two modes: instant seal and the standard consensus mechanism. The result analysis shows that FN-DSA-512 performed best under NIST security category 1 variants, ML-DSA-65 among NIST security category 3 variants and FN-DSA-1024 among NIST security category 5 variants. 
\end{abstract}


\section{Introduction}
Blockchain technology is the backbone for many decentralised applications, including banking, financial services, healthcare, supply chain management, etc. As quantum computers become realistic, the risk of breaking classical cryptographic algorithms is also increasing. Multiple organisations have started developing their post-quantum migration blueprints. To address the challenge of post-quantum attacks on current blockchain technology, there is a need to integrate quantum key distribution (QKD), a novel  Quantum Byzantine Fault Tolerance (Q-BFT) consensus mechanism, quantum random number generation (QRNG), as well as post-quantum digital signature algorithms \cite{reddy2025quantum}. The Polkadot Substrate blockchain prominently uses two signature algorithms: Sr25519 and ECDSA. The Sr25519 signature scheme utilises a highly secure curve derived from Curve25519 and uses Schnorr 
signatures. The ECDSA signature scheme uses the secp256k1 curve. Both these signature algorithms are 
classical cryptographic algorithms and are not recommended against post-quantum attacks.  

Under the Post-Quantum standardisation project, the National Institute of Standards and Technology (NIST) released the draft versions of the first three Post-Quantum Encryption Standards in 2023. These algorithms were CRYSTALS-Kyber (later renamed ML-KEM), CRYSTALS-Dilithium (later renamed ML-DSA), and the Sphincs+ algorithm (later renamed SLH-DSA) \cite{nistNISTReleases}. In 2024, the ML-DSA and SLH-DSA were approved and published by NIST under FIPS-204 \cite{nistfips204} and FIPS-205 \cite{nistfips205}, respectively and made available for operational use. The fourth round of the NIST Post-Quantum Cryptography Standardisation Process also selected the Falcon algorithm (renamed as FN-DSA) in 2025 \cite{1274226}. As per the latest update shared in 2025, the draft standard FIPS-206 has been prepared and is under consideration for approval \cite{fipsstatus2025}. FIPS-206 (FN-DSA) is still in development and has not yet been finalised as a final standard.

The three post-quantum digital signature algorithms use different mathematical foundations. ML-DSA and FN-DSA are based on lattice-based cryptography, whereas SLH-DSA is based on hash-based cryptography. ML-DSA (Module-Lattice-Based Digital Signature Algorithm) uses mathematical structures called module-lattices. The security of this algorithm depends on the difficulty of solving problems related to the Module Learning With Errors (MLWE) and Short-Vector Problems. In ML-DSA, a random seed is generated and expanded into a public matrix $A$ and two small secret vectors $s_1$ and $s_2$ are generated with small coefficients in $[-\eta, \eta]$. The algorithm then generates a key pair using equation \ref{ml-dsa-key}, where $A$ and $t$ form the basis of the public key and $s_1$ and $s_2$ act as the secret. To generate the signature, the signer uses the private vector and a randomly generated masking vector $y$, as given in the relation $\mathbf{z} = \mathbf{y} + c.\mathbf{s}_1$ \cite{nistfips204}.

\begin{equation} \label{ml-dsa-key}
  \mathbf{t} = \mathbf{A}.\mathbf{s}_1 + \mathbf{s}_2
\end{equation}
 
The receiver uses the public key, the original message and the received signature to verify the signature. The public matrix $\mathbf{A}$ is reconstructed from the public seed. The resultant $t$ is split into high bits $t_1$ and low bits $t_0$. Only $t_1$ goes in the public key, which keeps it small. The public key consists of the seed used to generate the matrix $\mathbf{A}$ and the high-order component $\mathbf{t}_1$. The private key holds the seeds, $s_1$, $s_2$, $t_0$, and a hash of the public key. In ML-DSA, signing of a transaction or message begins with hashing the public key and message to get $\mu$. The signer then samples a random masking vector $y$ with fairly large coefficients. Using the public matrix $\mathbf{A}$, the signer calculates $(w = A.y)$ and extracts its high-bit representation $w_1$. The signer computes a cryptographic hash of $\mu$ and $\mathbf{w}_1$ to generate the challenge polynomial $c$, which has a small number of non-zero coefficients equal to $+1$ or $-1$. The polynomial $c$ and the private vector $s_1$ are used to calculate the response vector $z$ as shown in equation \ref{vect_z}. To check that the response vector and low-bit components satisfy the required bounds, rejection checks such as $z$ is too large or the low bits of $(w - c. s_2)$ are too large are performed. In case of failure of any condition, the intermediate values are discarded by the signer, and the signing process is repeated with a new masking vector. If the process is successful, the signature is generated using the challenge hash, response vector and hint vector. 
	
\begin{equation}
\label{vect_z}
\mathbf{z} = \mathbf{y} + c.\mathbf{s}_1
\end{equation}

In ML-DSA, the verification process involves the sender's public key, the original message and the received signature. The verifier first recomputes the message representative $(\mu)$ by hashing the public-key hash value together with the original message. After this, the verifier uses the public matrix $\mathbf{A}$, response vector $\mathbf{z}$, challenge polynomial $c$, and public vector $\mathbf{t}_1$ to reconstruct an approximation of the original commitment as shown in equation \ref{mldsa_recons}. The hint vector $\mathbf{h}$ is then applied to correct the rounding differences and also to recover the high-bit representation $\mathbf{w}_1$. The value $d$ is the parameter used in the power-of-two decomposition which is fixed at 13 for all three variants of ML-DSA. Finally, the verifier checks that the response vector satisfies the required norm constraint and recomputes the challenge hash using ($\mu$, $\mathbf{w}_1$). The signature is only accepted if the recomputed challenge matches the challenge contained in the received signature and also all validity conditions are satisfied \cite{nistfips204}.     

\begin{equation}
\label{mldsa_recons} 
\mathbf{w} =
\mathbf{A}.\mathbf{z}
-
c.\mathbf{t}_1.2^d
\end{equation}

FN-DSA (FFT-Based NTRU-Lattice Digital Signature Algorithm) uses NTRU lattices and Fast Fourier Transform (FFT) techniques and is capable of producing compact signatures and public keys. FN-DSA generates short secret polynomials $f$ and $g$. These are then used to construct an NTRU lattice and derive the public key. The private key contains the secret lattice basis, which is used for signing. The mathematical relationship is given as $fG - gF = q$, which is fundamental in constructing the private lattice basis. In this relation, \(f,g,F,G\) are polynomials, and \(q\) is a modulus \cite{fipsstatus2025}. FN-DSA uses a different approach from ML-DSA. A challenge and response vector is not used in FN-DSA to construct a signature, but it uses a Gentry–Peikert–Vaikuntanathan (GPV) framework-based technique known as hash-and-sign. The signing process starts by combining a random salt with the message. This combination is then passed through a hash function to obtain a polynomial target as shown in equation \ref{fn-dsa-sign}. The equation shows the random salt as $r$, the message as $M$ and $c$ is represented in a polynomial ring modulo $q$. 

\begin{equation}
\label{fn-dsa-sign}
c = \operatorname{HashToPoint}(r \parallel M)
\end{equation}

Using the private NTRU lattice basis, the signer applies Gaussian sampling to generate two short polynomials, $s_1$ and $s_2$, satisfying equation \ref{fn-dsa-shortpoly}, where h is the public key. 

\begin{equation}
\label{fn-dsa-shortpoly}
s_1+s_2h=c \pmod q
\end{equation}

The signature consists of the random salt $r$ and the polynomial $s_2$. The polynomial $s_1$ is reconstructed during the verification process. During the signature verification process, the receiver first recomputes the message-derived target $c$. The verifier reconstructs the missing polynomial using the public key $h$ and received signature component $s_2$, as given in equation \ref{fn-dsa-verify}.

\begin{equation}
\label{fn-dsa-verify}
s_1=c-s_2h \pmod q
\end{equation}

The verifier then checks whether the reconstructed polynomial pair ($s_1$, $s_2$) satisfy the required squared Euclidean norm constraint as per equation \ref{fn-dsa-poly}. The signature is accepted only if the NTRU relationship is satisfied and the norm constraints pass \cite{fipsstatus2025}. 

\begin{equation}
\label{fn-dsa-poly}
\|s_1\|^2+\|s_2\|^2 \leq \beta^2
\end{equation}

SLH-DSA (Stateless Hash-Based Digital Signature Algorithm) uses cryptographic hash functions rather than lattice mathematics. To generate a key pair, three random values, a secret seed (SK.seed), a secret PRF key (SK.prf) and a public seed (PK.seed), are generated. A hierarchy of hash-based Merkle trees known as a hypertree is constructed using the secret seed. The root of this tree becomes part of the public key, such as $PK = (PK.seed, PK.root)$. The private key is the combination of the secret seeds and the public root. Three important mechanisms- Winternitz One-Time Signature, Forest of Random Subsets and Merkle hypertree are used for signature generation \cite{nistfips205}.

SLH-DSA uses cryptographic hash functions and a hierarchical structure of hash-based signatures. SLH-DSA combines WOTS+ (Winternitz One-Time Signature Plus), FORS (Forest of Random Subsets), and a Merkle hypertree. IN SLH-DSA, the signing process begins by generating a randomisation value using a secret pseudorandom function as shown in equation \ref{slh-dsa-pseudo}.

\begin{equation}
\label{slh-dsa-pseudo}
R =
\operatorname{PRF}_{SK.prf}
(\mathrm{opt\_rand},M)
\end{equation}

This randomisation value is then combined with the public seed, public root and the original message to calculate the message digest as shown in equation \ref{slh-dsa-digest}.

\begin{equation}
\label{slh-dsa-digest}
md =
H_{\mathrm{msg}}
(R, PK.seed, PK.root, M)
\end{equation}

This computed digest determines which FORS key, XMSS tree and WOTS+ key will be used. The signing process is performed in three stages. The first stage is a FORS signature which is a selected secret value used to sign portions of the message digest. Every selected value is accompanied by an authentication path which helps the verifier in reconstructing the corresponding FORS public key. The second stage is the WOTS+ signature. In this stage, the resulting FORS public key is signed using a WOTS+ one-time signature. Repeated hash operations are applied to secret values with the number of operations determined by the message-derived values. The third stage is a Merkle hypertree which involves WOTS+ public key authentication through a hierarchy of XMSS Merkle trees. The final signature can be represented as given in equation \ref{slh-dsa-signature}. In this equation, the hypertree signature is represented as $SIG_{HT}$.

\begin{equation}
\label{slh-dsa-signature}
SIG =
(R,SIG_{\mathrm{FORS}},SIG_{\mathrm{HT}})
\end{equation}

The message digest $md$ can be computed using the message $M$, a randomisation value $R$, and the public key components
$PK.seed$ and $PK.root$ as given in equation \ref{slh-dsa-md}. This digest helps in determining the FORS indices and the relevant hypertree components which are used in the signature generation stage. During verification, the receiver recomputes the message digest and reconstructs the FORS public key from the signature as shown in equation \ref{slh-dsa-verify}. 

\begin{equation}
\label{slh-dsa-md}
md = H_{\mathrm{msg}}
\left(R, PK.seed, PK.root, M\right)
\end{equation}

\begin{equation}
\label{slh-dsa-verify}
PK_{\mathrm{FORS}} =
\operatorname{FORS.pkFromSig}
(SIG_{\mathrm{FORS}},md)
\end{equation}

The next step is to reconstruct the corresponding public key and root of the hypertree using the WOTS+ signature and Merkle authentication paths as shown in equation \ref{slh-dsa-hypertree}. Finally, the reconstructed root is matched with the trusted root contained in the public key. If both roots are matched, the signature is accepted. 

\begin{equation}
\label{slh-dsa-hypertree}
PK'_{\mathrm{root}} =
\operatorname{HT.Verify}
(PK_{\mathrm{FORS}},SIG_{\mathrm{HT}},PK.seed)
\end{equation}

Table \ref{table:benchmarking_pqdsa} compares three Post-Quantum Digital Signature Algorithms (PQ-DSAs) for parameters such as keygen latency, signing latency, public key size, signature size and the related NIST security category. All these variants are implemented using the Rust programming language for 1000 iterations. The results show the comparative analysis of these variants in normal applications without running them on a blockchain. This experiment's results help in understanding the comparative performance benchmarking of all variants on normal applications. For each iteration, a 50 KiB text message is randomly created, and a digital signature is created and verified using all PQ-DSAs. There are three variants of ML-DSA, two variants of FN-DSA and twelve variants of SLH-DSA. 

\begin{table}[htbp]
\caption{Comparative performance evaluation of three PQ-DSAs for a batch of 1000 iterations}
\begin{center}
\resizebox{\columnwidth}{!}{\begin{tabular}{l c c c c c c}
\hline
\makecell{PQ-DSA \\ Variants} & \makecell{Avg Keygen \\ Latency \\ (ms)} & \makecell{Avg Sign \\ Latency \\ (ms)} & \makecell{Avg Verify \\ Latency \\ (ms)}	& \makecell{Public \\ Key Size \\ (Bytes)}	& \makecell{Signature \\ Size \\ (Bytes)} & \makecell{NIST \\ Security \\ Category} \\
\hline
ML-DSA-44&	0.074&	0.388&	0.232&	1313&	2420&	2 \\
ML-DSA-65&	0.124&	0.588&	0.275&	1953&	3309&	3 \\
ML-DSA-87&	0.219&	0.737&	0.344&	2593&	4627&	5 \\
FN-DSA-512&	7.103&	0.566&	0.288&	897&	809&	1 \\
FN-DSA-1024& 17.898&	0.761&	0.267&	1793&	1577&	5 \\
SLH SHA2-128s&	16.851&	139.512&	0.275&	32&	7856&	1 \\
SLH SHA2-128f&	0.303&	8.633&	0.980&	32&	17088&	1 \\
SLH SHA2-192s&	60.618&	640.303&	0.680&	48&	16224&	3 \\
SLH SHA2-192f&	1.067&	29.229&	1.688&	48&	35664&	3 \\
SLH SHA2-256s&	31.901&	526.776&	0.778&	64&	29792&	5 \\
SLH SHA2-256f&	1.951&	48.831&	1.353&	64&	49856&	5 \\
SLH Shake-128s&	97.086&	732.155&	0.839&	32&	7856&	1 \\
SLH Shake-128f&	1.497&	37.167&	2.231&	32&	17088&	1 \\
SLH Shake-192s&	143.003&	1280.466&	1.164&	48&	16224&	3 \\
SLH Shake-192f&	2.231&	59.995&	3.247&	48&	35664&	3 \\
SLH Shake-256s&	96.156&	1134.162&	1.661&	64&	29792&	5 \\
SLH Shake-256f&	6.004&	122.657&	3.281&	64&	49856&	5 \\
\hline
\end{tabular}}
\label{table:benchmarking_pqdsa}
\end{center}
\end{table}

\section{Research Methodology}
\begin{figure}[htbp]
    \centering
    \includegraphics[width=0.99\columnwidth]{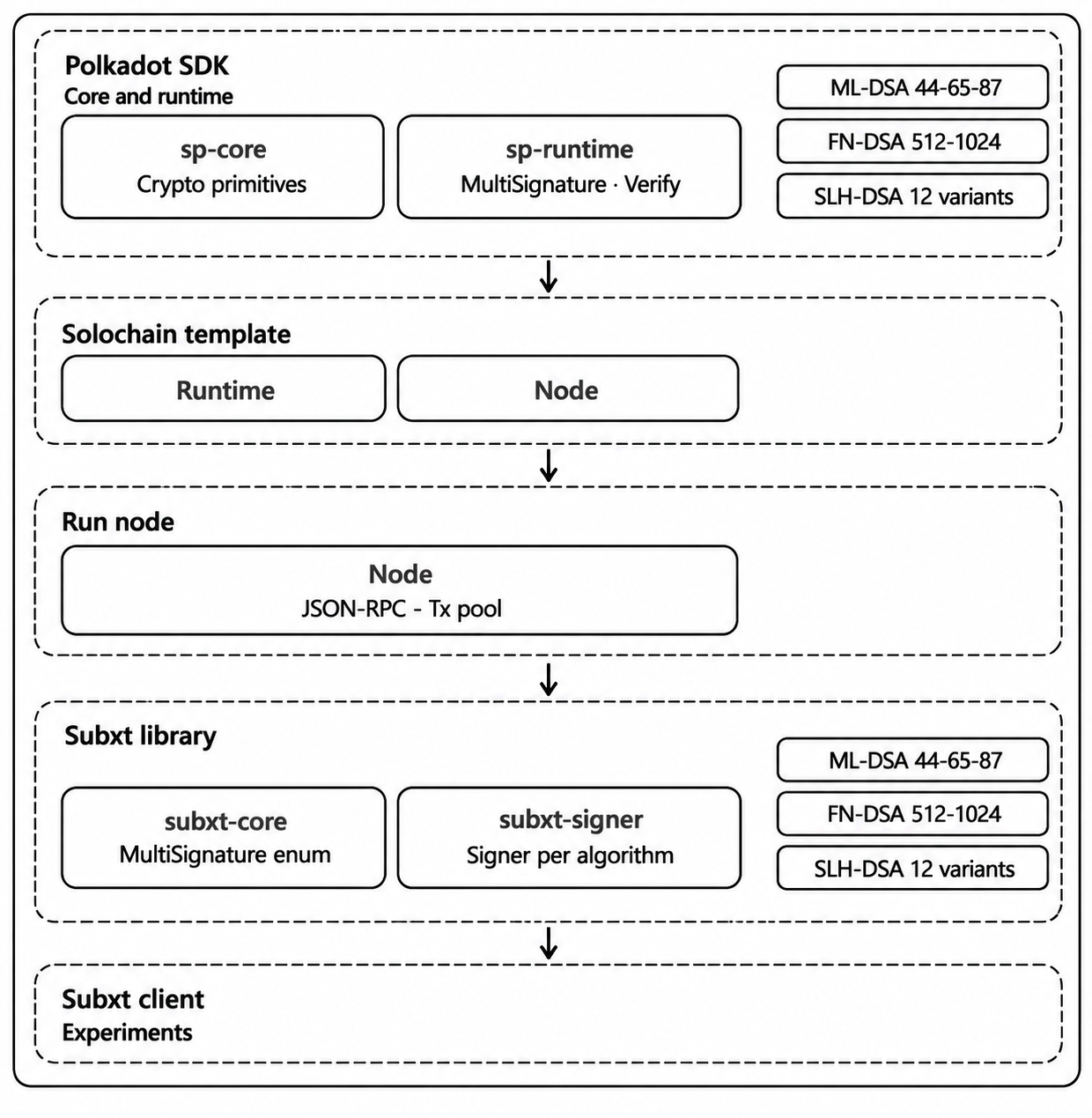}
    \caption{PQ-DSA Integration Architecture}
    \label{fig:pqdsa_architecture}
\end{figure}

The signature and key sizes of different versions of PQDSA algorithms vary significantly. A systematic research methodology is applied to test the usability of these algorithms in a blockchain environment. Polkadot Substrate is selected as a base blockchain platform to perform all experiments. The Polkadot Software Development Kit (SDK) by Parity Technologies is an open-source framework that supports custom blockchain development and testing. The SDK can be used to develop decentralised applications, create a standalone blockchain (Solochain) or a parallel blockchain (Parachain) that runs alongside other chains and connects to Polkadot's central relay chain. Parachains can use shared security and cross-chain communication and are hence very fast to develop and deploy \cite{parity-github}. In this experiment, the Polkadot SDK Solochain template is modified, which is a starter framework for developing standalone blockchains using the Polkadot SDK. The template provides a simplified approach to building and running a custom blockchain with a node, runtime logic and configurable pallets. The Polkadot SDK is used to derive the Solochain template and is available as a preconfigured environment with built-in features such as cryptographic primitives, networking, consensus mechanisms, etc. In the Polkadot Substrate blockchain ecosystem, the Subxt client library is used to interact with a running blockchain node built using the Polkadot SDK. It offers a Remote Procedure Call (RPC) Application Programming Interface (APIs)  for safe and efficient communication. The Subxt library enables developers to query on-chain data, submit transactions and monitor blockchain events. All these components of the Polkadot Substrate blockchain, the Polkadot SDK, Solochain template and Subxt library are written in the Rust programming language \cite{polkadot-doc}. Fig. \ref{fig:pqdsa_architecture} shows the overall architecture of various PQ-DSA integrations in the Substrate blockchain.

The integration of ML-DSA, FN-DSA and SLH-DSA is carried out in all three components for all versions of PQ-DSA algorithms. The Subxt client uses the PQ-DSA algorithm to create, sign, and submit a transaction to the running Solochain node. The running Solochain node should support the PQ-DSA algorithm and verify the transaction before finalisation. The running Solochain node is created using the Polkadot SDK, which should also support the PQ-DSA cryptographic primitives. So, all three PQ-DSA algorithms are first integrated into a forked Polkadot SDK at the core and runtime levels. The Solochain template was also modified so that it can validate, verify and finalise the transactions created by any PQ-DSA algorithm. The client-side integration is completed by adding signers for all versions of all three PQ-DSA algorithms in the Subxt client library. A custom Subx client was also developed, which can use the modified Subxt library for creating, signing and submitting the transactions. 

Libraries with Pure Rust implementations were used to integrate PQ-DSA algorithms. For ML-DSA integration, the library qp-rusty-crystals-dilithium (version = "2.1.0") \cite{dilithium-crate} was used. FN-DSA algorithm is integrated using the falcon-rs (version = "0.2.4") \cite{falcon-crate} Rust library, and for SLH-DSA, the Rust implementation purecrypto (version = "0.6.29") \cite{sphincs-crate} was used. The deterministic keypair generation methodology was used when generating the key pair using any PQ-DSA variant. The constant-time (CT) variant of FN-DSA is preferred for these experiments because of its capability to mitigate side-channel attacks. As shown in Fig. \ref{fig:pqdsa_architecture}, the transaction lifecycle will follow the following steps: A deterministic key pair is generated on the client side using a variant of any PQ-DSA algorithm. A transaction payload will be created using the Subxt library and signed using that particular variant of the PQ-DSA algorithm. The signed extrinsic is then submitted by the Subxt client to the running Solochain node. The running node will verify and validate the transaction using the particular PQ-DSA variant. Once the transaction is verified, it will be executed and submitted for finalisation and block generation. To benchmark the PQ-DSA variants, two different experimental modes were conducted. In the first mode, the Solochain node was run in an instant seal mode where blocks were generated instantly without waiting for the consensus mechanism. In this mode, effectively one transaction from the experiment batch is included per block, except that other system transactions can be included in the same block if they arrive at the same time and are finalised together. This mode is particularly important for benchmarking latencies such as key generation latency, signing latency, end-to-end finality latency, etc. 

The second experimental mode was the standard block generation mode in which a consensus mechanism such as Authority Round (Aura), a form of Proof of Authority (PoA), is used to generate blocks at a regular interval, say six seconds. This mode was used to benchmark parameters such as throughput (transactions per block), 
average block size, total block consumption for batch processing, workload completion time, etc. The PQ-DSA variants are compared for multiple parameters, and hence it is difficult to select the most promising algorithms for Blockchain. To resolve this, TOPSIS (Technique for Order of Preference by Similarity to Ideal Solution) was used. This is a multi-criteria decision-making method that ranks options by measuring how close each choice is to the best possible solution and how far each is from the worst possible solution. \cite{ pandey2023review}. Algorithm 1 shows the proposed TOPSIS-based PQ-DSA variant ranking methodology. 

\begin{algorithm}[htbp]
\caption{TOPSIS-Based PQ-DSA Variants Ranking Analysis}
\label{alg:robust_topsis}
\begin{algorithmic}[1]
\State \textbf{Input:} PQ-DSA Variants Cost Matrix $X \in \mathbb{R}^{17 \times 2}$;
Weight Sets $W=\{w^{A},w^{B}, w^{C}, w^{D}, w^{E}\}$
\State \textbf{Output:} Rankings $\rho^{(k)}$ and Ranking Metrics $S$

\State $R \gets \textsc{Normalise}(X)$
\For{each weight vector $w^{(k)} \in W$}
    \State $C^{(k)} \gets \textsc{TOPSIS}(R,w^{(k)})$
    \State $\rho^{(k)} \gets \textsc{RankAlternatives}(C^{(k)})$
\EndFor
\State $S \gets \textsc{RankingAnalysis}(\{\rho^{(k)}\})$
\State \Return $\{\rho^{(k)}\}, S$
\end{algorithmic}
\end{algorithm}

In the proposed ranking methodology, all the values are first normalised using the min-max formula. The parameters are given different weights and ranked accordingly, as per the weights assigned to all parameters. The weighted matrix was prepared as per equation \ref{eq:weighted_matrix}.   

\begin{equation}
v_{ij}=w_j r_{ij},
\qquad i=1,\ldots,17,\quad j=1,2.
\label{eq:weighted_matrix}
\end{equation}

After this, the ideal and non-ideal solutions are computed by equation \ref{eq:ideal_solutions}. 

\begin{equation}
v_j^+ = \min_{1 \leq i \leq 17} v_{ij},
\qquad
v_j^- = \max_{1 \leq i \leq 17} v_{ij}.
\label{eq:ideal_solutions}
\end{equation}

Equation \ref {eq:separation_distances} was used to compute the separation distance from the ideal and non-ideal solutions. Equation \ref{eq:closeness} shows the resultant relative closeness coefficient, which is then used to rank the PQ-DSA variants. The rank of the alternatives is computed in descending order of \(C_i\), in which the highest coefficient corresponds to the most preferred alternative. The implementation of the proposed research methodology is available on our GitHub: https://github.com/singhraman84.  

\begin{equation}
D_i^+ = \sqrt{\sum_{j=1}^{2}(v_{ij}-v_j^+)^2},
\qquad
D_i^- = \sqrt{\sum_{j=1}^{2}(v_{ij}-v_j^-)^2}.
\label{eq:separation_distances}
\end{equation}

\begin{equation}
C_i = \frac{D_i^-}{D_i^+ + D_i^-},
\qquad i=1,\ldots,17.
\label{eq:closeness}
\end{equation}

\section{Result Discussion}
A local Solochain node was deployed for benchmarking and performance evaluation using an Ubuntu 22.04.5 LTS (Jammy Jellyfish) Virtual Machine (VM). The Ubuntu VM was configured with a single x64 13th Gen Intel Core i5-13400, 25 MHz, 10 Core processor, 20 GB (out of a total of 32 GB of physical machine) of DDR4 RAM and a 250 GB virtual hard disk. A client node is executed to interact with the modified Solochain node on the same physical machine. The experiments were performed in two modes; the first mode involved instant seal as the consensus mechanism with no waiting for block generation. Performance parameters like Key generation latency, signing latency, end-to-end finality latency and extrinsic size were captured in this mode. The second mode was the standard consensus mechanism with blocks generated every 6 seconds. Performance parameters such as transaction submission time, workload completion time, total block consumption, total KiB consumed, average throughput, and average block size were captured in this mode. For each PQ-DSA variant, a total of 1000 senders and receivers were created; senders were funded with a large initial amount, and a small amount was transferred from senders to receivers using the particular PQ-DSA algorithm. A batch of 1000 transactions was submitted to capture the performance parameter values individually for all variants in separate independent experiments under similar conditions. 

Table \ref{tab:results-summary-median} provides a comprehensive set of median values obtained for all evaluation parameters for all PQ-DSAs. 

\begin{table}[htbp]
\caption{Summary of median values of all performance parameters}
\begin{center}
\resizebox{\columnwidth}{!}{\begin{tabular}{l c c c c}
\hline
\makecell{PQ-DSA Variants} & \makecell{Key \\ generation \\ latency (ms)} & \makecell{Signing \\ latency \\ (ms)} & \makecell{End-to-end\\finality (ms)} &  \makecell{Extrinsic \\ size \\ (bytes)} \\
\hline
SR25519 & 0.01 & 0.013 & 92.72 & 148 \\
ECDSA & 0.013 & 0.018 & 92.22 & 149 \\
ML-DSA-44 & 0.05 & 0.399 & 88.106 & 3812\\
ML-DSA-65 & 0.096 & 0.527 & 91.859 & 5341\\
ML-DSA-87 & 0.176 & 3.704 & 93.284 & 7299\\
FN-DSA-512 & 5.37 & 0.226 & 90.446 & 1790\\
FN-DSA-1024 & 15.057 & 0.451 & 89.402 & 3454\\
SLH SHA2-128s & 17.06 & 138.565 & 302.545 & 7970\\
SLH SHA2-128f & 0.22 & 7.282 & 113.975 & 17204\\
SLH SHA2-192s & 26.548 & 294.485 & 476.981 & 16354\\
SLH SHA2-192f & 0.352 & 14.486 & 135.927 & 35796\\
SLH SHA2-256s & 16.724 & 282.399 & 474.840 & 29940\\
SLH SHA2-256f & 0.873 & 26.589 & 152.472 & 50004\\
SLH Shake-128s & 46.864 & 342.155 & 548.454 & 7970\\
SLH Shake-128f & 0.636 & 18.810 & 143.827 & 17204\\
SLH Shake-192s & 65.984 & 693.452 & 842.348 & 16354\\
SLH Shake-192f & 0.878 & 30.992 & 163.167 & 35796\\
SLH Shake-256s & 48.392 & 541.67 & 779.794 & 29940\\
SLH Shake-256f & 2.435 & 59.344 & 231.903 & 50004\\
\hline
\end{tabular}}
\label{tab:results-summary-median}
\end{center}
\end{table}

The key generation latency is 0.05 ms for ML-DSA-44 to as high as 65.98 ms for the SLH Shake-192s variant. Signing latency also varies from 0.226 ms for FN-DSA-512 to 693.452 ms for the SLH Shake-192s variant. Similarly, the end-to-end finality also varies significantly, for example, from 88.106 ms for ML-DSA-44 to 842.348 ms for the SLH Shake-192s. The extrinsic size is the total size of the signed transaction pack that the Subxt client prepares and submits to the running node. A large extrinsic size means more space will be required to store the transaction on chain, and this also means a low number of transactions per block. PQ-DSA extrinsic size is higher than that of classical signature algorithms. The minimum extrinsic size among PQ-DSAs is 1790 bytes for FN-DSA-512, and the highest is 50004 bytes for SLH 256f (SHA and Shake variants). 

To better understand the variation in the latencies, 95th percentile values are also computed. The 95th percentile values show that 95\% of transactions were completed under that latency. Table \ref{tab:results-summary-p95} provides a comprehensive set of 95th percentile values obtained for all evaluation parameters. The key generation latency of 0.057 ms was minimal for ML-DSA-44, whereas 76.294 ms was the highest for SLH Shake-192f among all PQ-DSAs. For signing latency, the minimum latency was 0.261 ms for FN-DSA-512, and the maximum latency was 1354.987 ms for SLH Shake-192s. The end-to-end latency for ML-DSA and FN-DSA was comparable to that of classical signature algorithms, with a range of 134.075 to 135.108 ms, which is a very promising result. 

\begin{table}[htbp]
\caption{Summary of 95th percentile values of all performance parameters}
\begin{center}
\resizebox{\columnwidth}{!}{\begin{tabular}{l c c c}
\hline
\makecell{PQ-DSA \\ Variants} & \makecell{Key \\ generation \\ latency (ms)} & \makecell{Signing \\ latency \\ (ms)} & \makecell{End-to-end\\finality (ms)} \\
\hline
SR25519 & 0.012 & 0.014 & 135.108\\
ECDSA & 0.013 & 0.019 & 134.892\\
ML-DSA-44 & 0.057 & 1.133 & 134.314\\
ML-DSA-65 & 0.109 & 1.832 & 134.297\\
ML-DSA-87 & 0.192 & 11.803 & 135.217\\
FN-DSA-512 & 11.236 & 0.261 & 134.075\\
FN-DSA-1024 & 25.647 & 1.247 & 134.125\\
SLH SHA2-128s & 22.069 & 147.769 & 1165.294\\
SLH SHA2-128f & 0.247 & 10.581 & 162.033\\
SLH SHA2-192s & 31.875 & 305.515 & 538.191\\
SLH SHA2-192f & 0.423 & 18.666 & 178.900\\
SLH SHA2-256s & 21.256 & 320.211 & 1886.224\\
SLH SHA2-256f & 2.857 & 32.186 & 195.084\\
SLH Shake-128s & 54.523 & 357.648 & 633.884\\
SLH Shake-128f & 2.224 & 24.028 & 183.888\\
SLH Shake-192s & 76.294 & 1354.987 & 944.932\\
SLH Shake-192f & 3.003 & 37.61 & 201.445\\
SLH Shake-256s & 56.086 & 588.816 & 881.292\\
SLH Shake-256f & 6.787 & 68.053 & 276.874\\
\hline
\end{tabular}}
\label{tab:results-summary-p95}
\end{center}
\end{table}

Table \ref{tab:results-summary-throughput} provides throughput and block utilisation evaluation for various signature algorithms for a workload of 1000 transaction bursts submitted to the running node. In terms of transaction submission time, workload completion time, total block consumption and average throughput parameters, ML-DSA and FN-DSA variants performed comparably to classical signature algorithms such as Sr25519 and ECDSA. The transaction workload was completed in 84 seconds for FN-DSA-512 and 96 seconds for ML-DSA-65 and FN-DSA-1024. The number of blocks consumed to store the burst of transactions was also within the range of 15 to 17 blocks. However, the biggest difference is in block size and total KiB consumed because of differences in extrinsic sizes. For classical signature algorithms, the average block size was 9.1 KiB, whereas it is much higher in PQ-DSA, as high as 2219.785 KiB for SLH SHA2-256f. The highest reported KiB consumed was 48836.031 KiB for SLH Shake-256f, whereas the lowest total KiB consumed among PQ-DSAs was 1748 KiB for FN-DSA-512. The highest workload completion time was 918 seconds for SLH Shake-192s. The highest number of blocks consumed to store a burst of transactions was 154 blocks for SLH Shake-192s. 

\begin{table}[htbp]
\caption{Throughput and block utilisation for a batch of 1000 transactions}
\begin{center}
\resizebox{\columnwidth}{!}{\begin{tabular}{l c c c c c c}
\hline
\makecell{PQ-DSA \\ Variants} & \makecell{Transaction \\ Submission \\ Time (s)} & \makecell{Workload \\ Completion \\ Time (s)} & \makecell{Total Block \\ Consumption} & \makecell{Total KiB \\ Consumed} & \makecell{Average \\ Throughput \\ (Tx/Block)} & \makecell{Average \\ Block \\ Size (KiB)}\\
\hline
SR25519 & 92.520 & 90 & 16 & 144.674 & 63.5 & 9.042\\
ECDSA & 93.067 & 90 & 16 & 145.650 & 63.5 & 9.103\\
ML-DSA-44 & 92.897 & 90 & 16 & 3726.706 & 63.5 & 232.919\\
ML-DSA-65 & 96.743 & 96 & 17 & 5220.058 & 59.824 & 307.062\\
ML-DSA-87 & 92.464 & 90 & 16 & 7131.979 & 63.5 & 445.749\\
FN-DSA-512 & 86.067 & 84 & 15 & 1748 & 67.67 & 116.533\\
FN-DSA-1024 & 98.769 & 96 & 17 & 3373.376 & 59.824 & 198.433\\
SLH SHA2-128s & 212.422  & 210  & 36 & 7789.117 & 28.778 & 216.364\\
SLH SHA2-128f & 106.590 & 102 & 18 & 16803.25 & 56.556 & 933.514\\
SLH SHA2-192s & 438.550 & 438 & 74 & 15983.891 & 14.514 & 215.999\\
SLH SHA2-192f & 117.106 & 114 & 20 & 34959.883 & 51 & 1747.994\\
SLH SHA2-256s & 428.355 & 426 & 72 & 29251.086 & 14.889 & 406.265\\
SLH SHA2-256f & 127.176 & 126 & 22 & 48835.266 & 46.455 & 2219.785\\
SLH Shake-128s & 505.316 & 504 & 85 & 7798.496 & 12.765 & 91.747\\
SLH Shake-128f & 118.323 & 114 & 20 & 16786.833 & 50.95 & 839.342\\
SLH Shake-192s & 920.593 & 918 & 154 & 15999.203 & 7.494 & 103.891\\
SLH Shake-192f & 132.603 & 132 & 23 & 34960.457 & 44.478 & 1520.020\\
SLH Shake-256s & 867.761 & 864 & 145 & 29265.059 & 7.897 & 201.828\\
SLH Shake-256f & 152.795 & 150 & 26 & 48836.031 & 39.462 & 1878.309\\
\hline
\end{tabular}}
\label{tab:results-summary-throughput}
\end{center}
\end{table}

\begin{figure}[htbp]
    \centering
    \includegraphics[width=0.9\columnwidth]{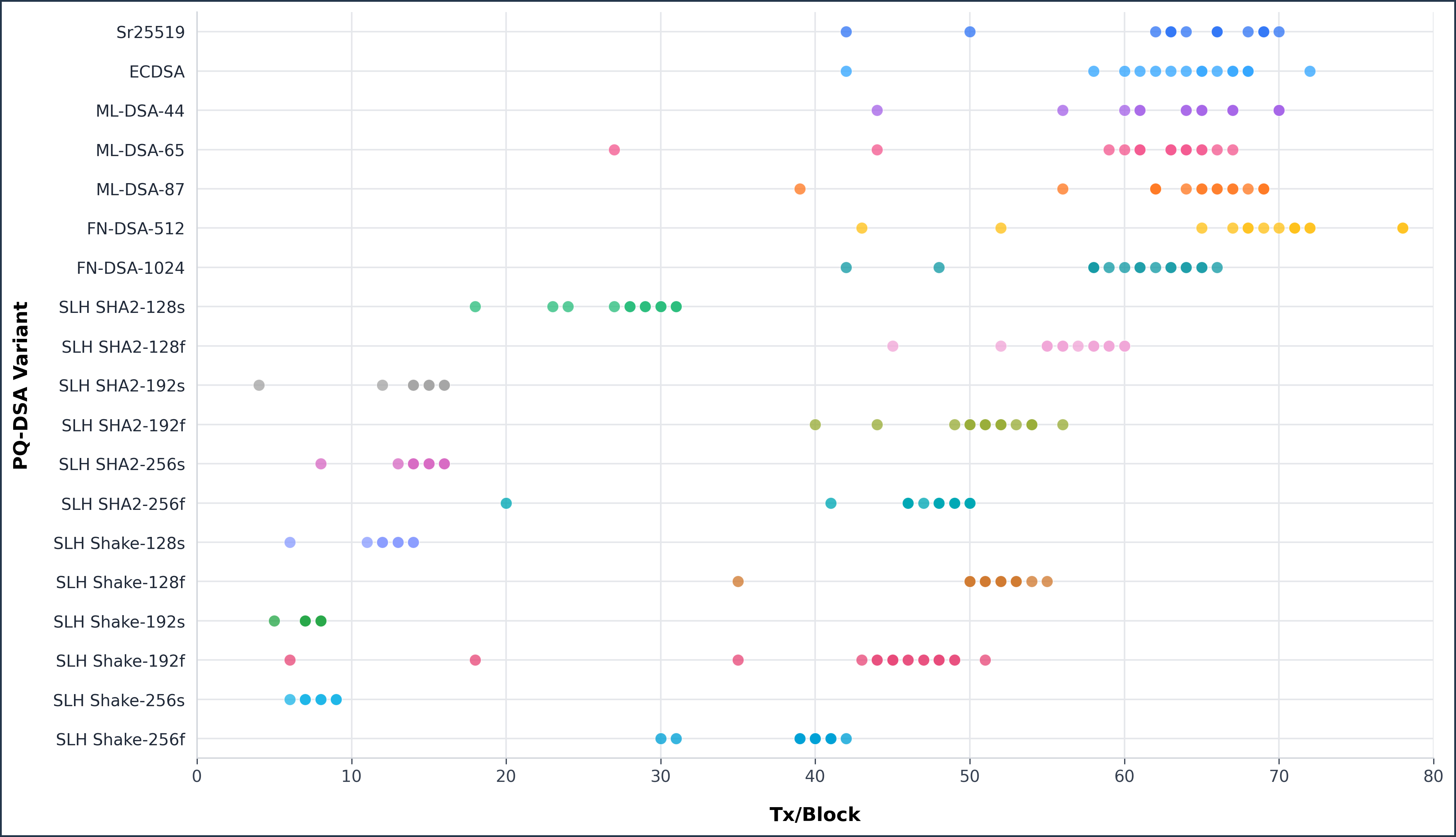}
    \caption{Scatter graph of transactions per block for Sr25519, Ecdsa, ML-DSA, FN-DSA and SLH-DSA}
    \label{fig:throughput_scatter}
  \end{figure}

Fig. \ref{fig:throughput_scatter} shows the number of transactions stored in various blocks for the workload batch for Sr25519, ECDSA, ML-DSA, FN-DSA, and SLH-DSA \& visualises the transaction packing efficiency. The x-axis shows the number of transactions stored in blocks. The points towards the right demonstrate more efficient transaction packing capacity for algorithms. Among PQ-DSAs, ML-DSA and FN-DSA variants have better transaction packing efficiency compared with SLH-DSA variants. Among SLH-DSA variants with small signature sizes has low transaction packing efficiency compared with faster variants.

\begin{figure}[htbp]
    \centering
    \includegraphics[width=0.9\columnwidth]{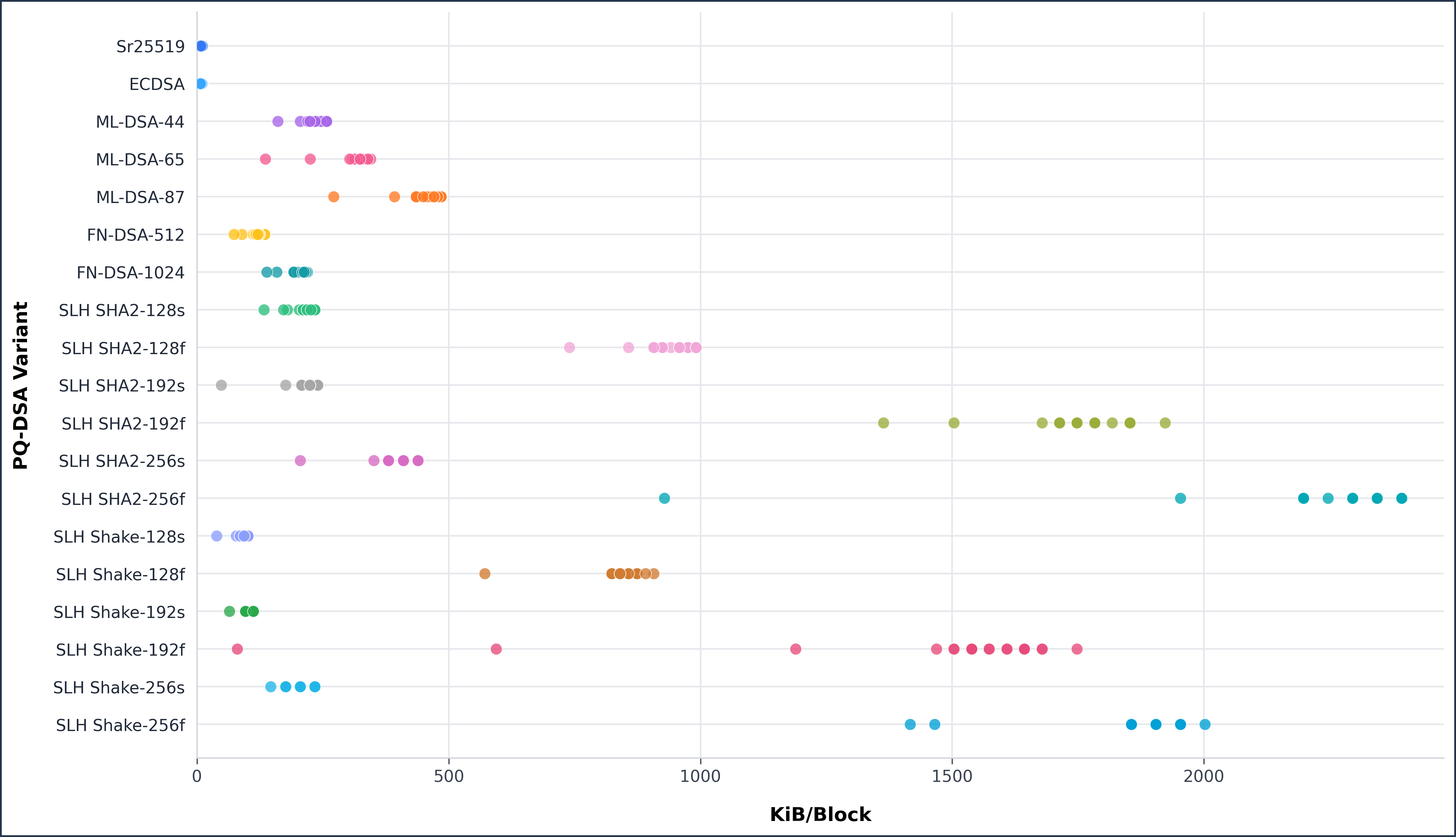}
    \caption{Scatter graph of blocksize (KiB) for Sr25519, Ecdsa, ML-DSA, FN-DSA and SLH-DSA}
    \label{fig:blocksize_scatter}
\end{figure}

Fig. \ref{fig:blocksize_scatter} shows the size of blocks in KiB that were generated to store the workload batch for Sr25519, ECDSA, ML-DSA, FN-DSA and SLH-DSA. Among PQ-DSAs, algorithms like FN-DSA-512, SLH Shake-128s and SLH Shake-192s performed well. However, the block sizes of classical algorithms are still outperforming because of their small extrinsic sizes. 

\begin{figure*}[htbp]
    \centering
    \includegraphics[width=0.7\textwidth]{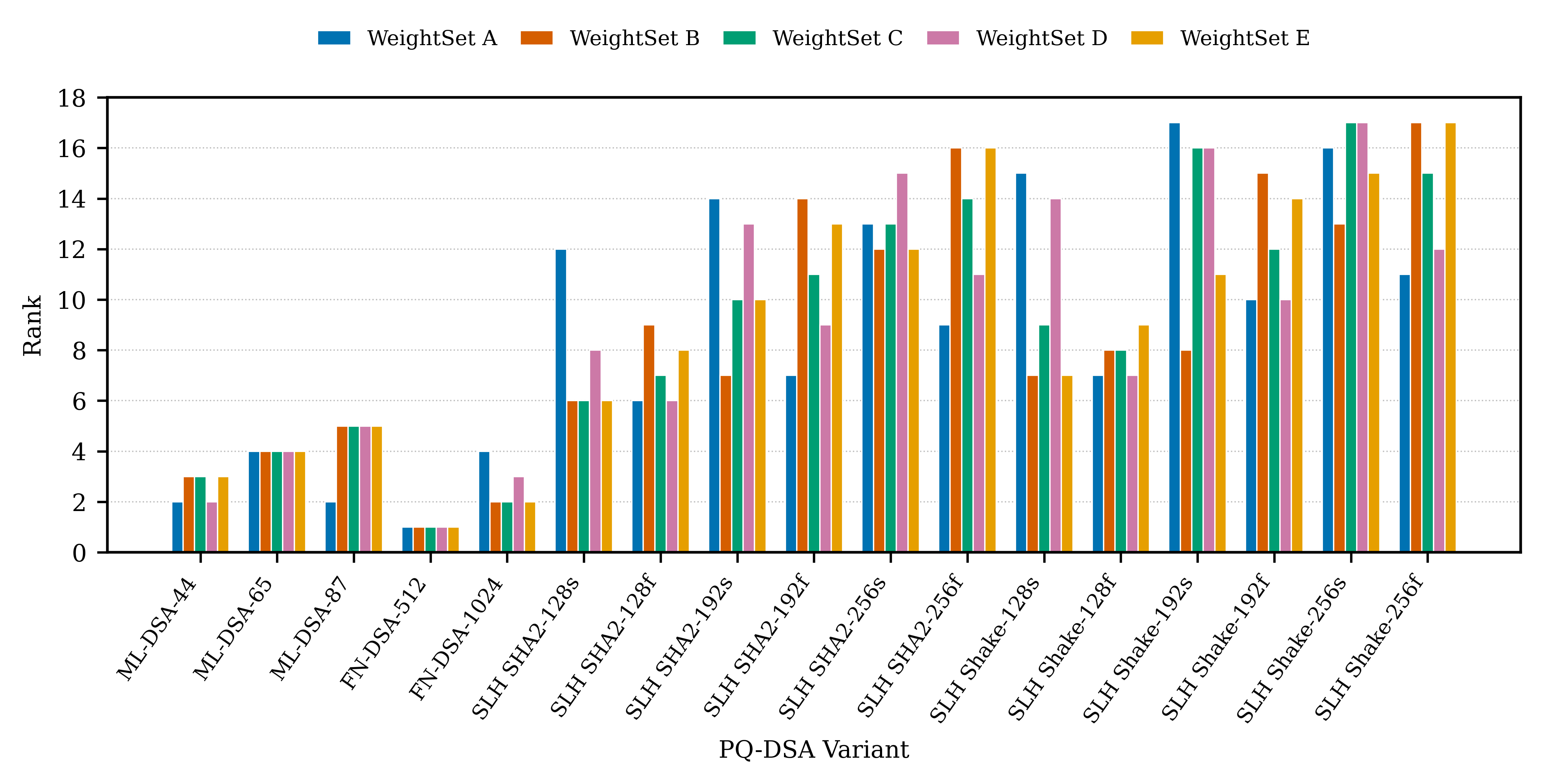}
    \caption{Rank comparison for various weight sets for all variants of ML-DSA, FN-DSA and SLH-DSA}
    \label{fig:pqdsa_rank_analysis}
\end{figure*}

Fig. \ref{fig:pqdsa_rank_analysis} shows the ranks obtained by TOPSIS analysis for all variants of ML-DSA, FN-DSA and SLH-DSA using various weight combinations. A lower rank means a better solution. A correlation-based analysis shows that in Table \ref{tab:results-summary-throughput}, total block consumption and total KiB consumed are distinctive parameters, and all other parameters can be ignored for TOPSIS-based rank analysis. To calculate the ranks of preferences for all variants, these two parameters are considered for varying weight combinations. In Fig. \ref{fig:pqdsa_rank_analysis}, weight set A means the total block consumption parameter is given 100\% weight; weight set B means the total KiB consumed is given 100\% weight. Weight set C means both parameters are given 50\% weight. Weight set D means total block consumption is given 66.7\% weight and total KiB consumed is given 33.3\% weight. The weight set E reflect a situation where total blocks consumed are given 33.3\% weight and total KiB consumed are given 66.7\% weight for rank analysis.

The rank analysis shows that, overall, FN-DSA-512 performed best among all variants of ML-DSA, FN-DSA and SLH-DSA, which is a NIST security category 1 algorithm. For NIST security category 3 algorithms, ML-DSA-65 performed best among all PQ-DSA variants. For NIST security category 5, FN-DSA-1024 is the best-performing variant among all PQ-DSA variants. As per the rank analysis, the worst-performing variants are SLH variants such as Shake-256s for multiple weight set combinations.

\section{Conclusions}
The release of the NIST-standardised post-quantum digital signature algorithms has paved the way for post-quantum migration. The present classical cryptographic primitives of blockchain technology are perceived as a risk and should be considered for migration to post-quantum signature algorithms. This research investigates the integration of all variants of ML-DSA, FN-DSA and SLH-DSA in the Polkadot Substrate blockchain and analyses the suitability of these signature algorithms. The results analysis shows that the migration to post-quantum will require significant consideration in terms of total memory required as well as the time taken for transactions to finalise as well as blocks to be produced. The results analysis shows that, for NIST security category 1, the FN-DSA-512 variant is the most suitable among all post-quantum digital signatures. For NIST security category 3, ML-DSA-65 is the best-performing algorithm, whereas for NIST security category 5, FN-DSA-1024 turns out to be the best-performing algorithm among all PQ-DSA variants. For a burst of 1000 transactions, the number of blocks required to store the transactions is 15, 17, and 17 for FN-DSA-512, ML-DSA-65 and FN-DSA-1024, respectively. The total memory required to store these transactions is 1748 KiB, 5220.058 KiB and 3373.376 KiB for FN-DSA-512, ML-DSA-65 and FN-DSA-1024, respectively. The average time required to complete the workload of 1000 transactions is 84 seconds, 96 seconds and 96 seconds for FN-DSA-512, ML-DSA-65 and FN-DSA-1024, respectively. The comprehensive result analysis suggests that FN-DSA-1024 is the winner among the PQ-DSA algorithms for blockchain technology, which provides the highest NIST-categorised security and performs comparably to other best-performing PQ-DSA algorithms.   

\bibliographystyle{IEEEtran}
\bibliography{references}

\end{document}